\documentclass[11pt,a4paper]{article}
\usepackage[T1]{fontenc}
\usepackage[utf8]{inputenc} 
\usepackage{graphicx}
\usepackage{amsmath,amssymb}
\usepackage{cite}
\usepackage[colorlinks=true,linkcolor=blue,citecolor=blue,urlcolor=blue]{hyperref}
\usepackage{orcidlink}
\usepackage{comment}

\usepackage{QCDEX2026}
\usepackage {ulem} 
\def\bfk{\bf k}
\def\veck{{\bf k}}
\def\vecK{{\bf K}} 
\def\vecb{{\bf b}}
\def\nbar{{\bar n}}
\def\bfv{\bf v}

\begin{document}

\noindent\includegraphics[width=0.4\textwidth]{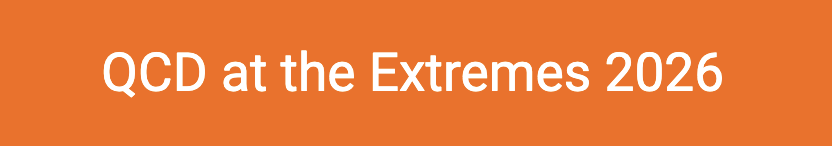}\par
\vspace{0.6em}
\begin{center}
  {\LARGE\bfseries Zero Momentum mode in gauge theories and QCD temperature
  \par}
  \vspace{0.8em}
  {\large
    Giulia Pancheri$^{1,3,*}$\orcidlink{0000-0001-9953-3824}
    \quad and\quad Yogendra Srivastava$^{2,3}$\orcidlink{0000-0002-7293-561X}\par}
  \vspace{0.5em}
  {\small
    $^{1}$ INFN Frascati National Laboratories, Via Enrico Fermi 56, Frascati, I00044, Italy
    \par
    $^{2}$ INFN Perugia, c/o Physics \& Geology Department, University of Perugia, Perugia, Italy
    \par
    $^{3}$ CREF, Enrico Fermi Center for Study and Research, Via  Panisperna, 89a, Rome, 00184, Italy
    \par}
  \vspace{0.35em}
  {\small $^{*}$Corresponding author: \href{mailto:giulia.pancheri@lnf.infn.it}{giulia.pancheri@lnf.infn.it}\par}
  \vspace{0.35em}
  {\small\itshape refereed by the conveners of QCDEX2026\par}
\end{center}
\vspace{0.5em}
 
\begin{abstract}
We revisit soft photon resummation in QED and use a semi-classical  formalism  developed by Bruno Touschek which allows to separate zero momentum modes. We  examine  their existence  on boundary conditions, and consider three different cases:  QED interactions for two cases  when the photon probes matter and an extension to QCD  to obtain the transverse momentum distribution of soft gluons in hadronic collisions. An ansatz for the zero momentum mode in QCD as being at  the origin of the forward peak in proton-proton scattering is presented. 
\end{abstract}

\section{Introduction}  
\label{sec:introduction}
The well known problem that  infrared photons are emitted with infinite  probability when their energy $\hbar \omega \rightarrow 0$ became of interest in parallel with the development of electron circular accelerators, Ref.~ \cite{Bethe:1937}. Partly resolved by Bloch and Nordsieck  in Ref.~\cite{Bloch:1937pw},  the first order calculation of the divergence was shown to  cancel by Schwinger, who also made the hypothesis of exponentiation of the finite correction, Ref.~\cite{Schwinger:1949}. Major contributions followed,  with Refs.~\cite{Thirring:1951cz,Brown:1952,Jauch:1954,Jauch:1955,Lomon:1956,Yennie:1957,Lomon:1959,Yennie:1961,Erikson:1961}, reaching maturity in a  seminal paper on the summation of an infinite number of  infrared photons (and gravitons, as a bonus) by Weinberg in \cite{Weinberg:1965nx}. 

Weinberg analyzed how soft photon emission modifies the transition rate for a generic transition process $\Gamma_{\beta \alpha}^0$, and obtained  the energy distribution of soft photons,   separately summing real photons and virtual photons. He tracked  energy and momentum  conservation through a  systematic addition of one more photon at a  time,  with a  fictitious photon mass, which cancelled when the probability  for real photon emission was multiplied with the one by virtual photons. A similar strategy was adopted for infrared gravitons. Weinberg's  finite expression for the transition rate  $|\alpha> \rightarrow  |\beta>$ accompanied by an overall soft (photon or graviton)  energy emission $E_W$ ($E$ in Weinberg's notation),   was written as 
\begin{equation}
   \Gamma^{QED,grav}_{\beta \alpha}(\le E_W)=b[A(QED,grav)]\big{(}\frac{E_W}{\Lambda_W}\big{)}^{A(QED,grav)}\Gamma_{\beta 
 \alpha}^0 \label{eq:weinberg1}
 \end{equation}
   with $\Gamma_{\beta \alpha}^0$ the rate without the inclusion of soft quanta,  and $\Lambda_W$ ($\Lambda$ in Weinberg's notation)   an ultraviolet cut off. The factor $b$ is a function of the quatity $A$ which depends  on the process, through its energy scale and interaction type. The factor A is obtained  through the angular integration of the single soft photon (or graviton) distribution, as 
   \begin{equation}
  A^{QED}= (-)(\frac{1}{8\pi^2})\sum_{n,m}{\frac{(e_n\eta_n)(e_m\eta_m)}{\beta_{nm}}}
\times \ln\big{(}\frac{1+\beta_{nm}}{1-\beta_{nm}}\big{)} \label{eq:weinberg2} \end{equation} 
where $e_n$ and $\eta_m$ are   charge of particle $n$ and the sign $\mp$ for an incoming (outgoing) particle, 
$\beta_{nm}$ the relative velocity of  particles $n$ and $m$  in the  rest  frame of either, 
\begin{equation}
\beta_{nm}= \big{[}1- \frac{m_n^2m_m^2}{(p_n\cdot p_m)^2}    \big{]}^{1/2}
   \end{equation} 
with $p_{n}$ their four-momentum. 
 
In this paper, we shall  revisit soft photon resummation to search for evidence of the  existence of zero momentum modes in gauge theories, exploiting  a formalism developed by Bruno Touschek in Refs.~\cite{Etim:1966zz,Etim:1967} for the application of realistic infrared radiative corrections to particle physics experiments. Such corrections had  became  mandatory with 
the construction of  electron positron accelerators, probing  higher energies and  requiring resummation to extract new physics from  novel detectors  and search for new particles.  Touschek's  formalism  showed  its power  
to extract the full width at half maximum, f.w.h.m.,  of a narrow resonance  in  Ref.~\cite{Greco:1975rm},  when the  $J/\Psi$  was discovered in 1974.

 We shall start in   Sec.~\ref{sec:ZMM-QED} 
  summarising  how Touschek's formalism     used the tools of statistical mechanics in a semi-classical derivation of the final exponentiated expression.   We shall recollect   how this  formalism   allows to distinguish  between a continuum vs a discrete distribution 
  and isolate the  zero momentum (ZMM) mode from the continuum in Ref.~\cite{Palumbo:1983aa}. 
We shall   highlight   the dependence 
 of the ZMM on the boundary conditions, and show that   this  mode cannot be realized in pure QED.  We shall then  examine the possibility that non vanishing boundary conditions  allow detection of such mode  in two cases, (i)  when photons probe matter as in  hadronic narrow resonance  production in  $e^+e^-\rightarrow V_h \rightarrow hadrons$
   in Sec.~\ref{sec:jpsi},  and (ii) in the case of  anomalous production of soft photons in  $e^+e^-\rightarrow Z^o \rightarrow \gamma + jets$ in Sec.~\ref{sec:QCD temperature}. We then  consider well known   extensions  of Touschek's formalism to soft gluon resummation, and, in Sec.~\ref{sec:QCD-kt},  turn to the QCD case    to extricate  ZMM effects  from   transverse momentum QCD distributions, with possible  applications to studies of  $W-p_t$ distributions and 
 proton proton  cross-sections.  An ansatz for  the strong coupling constant in the small transverse momentum limit,   will   be presented.

\section{Resummation and zero momentum mode in Touschek's formalism}
\label{sec:ZMM-QED}
Bruno Touschek  had been concerned with bremsstrahlung effects in $e^+e^-$ collisions since 1963, assigning, together with Raoul Gatto, thesis work to G. Altarelli and F. Buccella on   
single bremsstrahlung in  Ref.~\cite{Altarelli:1964aa}  and to P. Di Vecchia on double bremsstralung in \cite{Greco:1967zz}, calculations which highlighted the need to go beyond finite order perturbation theory for a precision extraction of the experimental measurements.
 It is not clear to the present  authors whether Touschek was aware of Weinberg's results when he started working on the problem of resummation in late 1965, but shortly after the appearance of Weinberg's 1965 paper the resummation formulae of Eqs.~(\ref{eq:weinberg1}),(\ref{eq:weinberg2}) were derived in QED by Bruno Touschek with the  aim    to perform realistic infrared radiative corrections to planned electron positron experiments.  Introducing observables  scales such as the experimental resolution $\Delta \omega$ and the collider beam energy $E$ in Refs.~\cite{Etim:1966zz,Etim:1967},   the collision cross-section $d^2\sigma_{exp}$, inclusive of the infrared correction factor,  was obtained through    a novel   approach based on a semi-classical treatment  of the probability distribution as 
 \begin{equation}
 \mathcal{N}(\beta) d^2\sigma_{exp}=\big{(}\frac{\Delta \omega}{E}\big{)}^\beta [1+\lambda]d^2\sigma_0, \ \ \ \ \ \ \ \beta=\frac{4 \alpha}{\pi} \big{(}\ln(2 \gamma)-\frac{1}{2}\big{)} \label{eq:BTdeltaomega}
 \end{equation} \label{eq:BTdsigma}
 with $\lambda$ to account for higher order perturbation theory contributions.This result was also  reached {\it via}    a coherent state approach  in Ref.~\cite{Greco:1967zza}.   
 
 Touschek's way is of interest because its first steps can be applied to both Abelian and non-Abelian gauge theories. As such  its extensions to strong interaction phenomenology, such as in   Refs.~\cite{Pancheri-Srivastava:1976vnx,Parisi:1979se,Curci:1979bg}, can  probe the infrared behaviour of the strong coupling constant, as shall be discussed later, but  Touschek's formalism deserves special attention also because the original expression in terms of discrete single photon distributions allows the separation and study of a possible zero mode in gauge theories, as shown in  Ref.~\cite{Palumbo:1983aa}.  
 
 Touschek obtained  
   the 4-dimensional probability distribution for 
   the emitted radiation in the scattering between charged particles, as 
   \begin{equation}
 d^4P( K)=\frac{1}{(2\pi)^4} \int d^4 x e^{- i K \cdot x - \sum_{\bf k} \bar{n}_{\bf k} [ 1 -e^{i  k\cdot x }]  } 
  \label{eq:d4P}
 \end{equation} 
following  these main steps:
 \begin{itemize}
 \item input  a product of Poisson distributions for the number of soft photon $n(\bfk)$ of momentum $\bfk$, as consequence of the Bloch-Nordsieck theorem, Ref.~ \cite{Bloch:1937pw}, 
\begin{equation}
  \label{eq:Poisson}
 P(\{ n_{\veck}\} )=\Pi_{\veck}\frac{\bar{n}_\veck^{n_{\veck}}}{\bar{n}_\veck !} e^{-\bar{n}_\veck}
 \end{equation} 
 \item sum over all $\bfk$ imposing   energy-momentum conservation
 \begin{equation}
d^4 P(K)=\sum_{\bfk}   P(\{ n_\veck \} ) \delta_4(\sum_\veck  k n_\veck -K) d^4 K  \label{eq:d4Pdiscrete}
\end{equation}
 \item   use the integral representation of the $\delta-$distribution  to exchange the sum with the product over $\bfk$ 
 \item take the continuum limit   and input the  e.m. current
 \end{itemize}
 To summarize, the   exponentiated expression for overall soft photon radiation is given as 
 \begin{equation}
 \label{eq:d4Pdiscrete}
d^4 P(K)=\sum_{\bfk}   P(\{ n_\veck \} ) \delta_4(k  n_\veck -K) d^4 K = \frac{d^4 K} {(2\pi)^4} \int d^4x e^{i K\cdot x -h(x)}
\end{equation}
 with
 \begin{equation}
 \label{eq:hx}
 h(x)=\sum_\veck  {\bar{n}}_\veck [1-e^{-i (k\cdot x)}]
 \end{equation}
 with the sum carried out over all \veck \  values, and 
 the average soft photon number with momentum $\veck$  obtained from the e.m. current  
 \begin{equation}
 \nbar (\veck)=(2\pi)^9\frac{| j_\perp(\omega,\veck)|^2}{\hbar \omega V} 
 \end{equation}

 For the usual  QED case of vanishing boundary conditions,  v.b.c., one can take the continuum limit in Equation~\eqref{eq:hx}. Upon   integration over the overall 3-momentum {\bf K}, one obtains the 
 energy distribution
 \begin{equation}
 dP(\omega)=  
 \frac{d\omega}{2\pi} \int_0^E dt e^{
 i\omega t -\int d^3\bar{n}_\veck [1-e^{-ikt}]} = 
 \frac{d\omega}{2\pi}\int dt e^{i\omega t -h(E,t)}=\frac{\beta}{N_{\beta}} \frac{d\omega}{\omega}\left(\frac{\omega}{E}\right)^{\beta} \label{eq:dPomega}
 \end{equation}
where  the exponentiated expression at the r.h.s. of Equation~\eqref{eq:dPomega}
 is very neatly obtained  under the condition that $\omega<E$, from  the analyticity properties of the function $e^{-h(E,t)}$, as shown in
  Ref.~\cite{Etim:1967}, 
with 
 \begin{eqnarray}
 h(E,t)=\beta \int_0^E \frac{dk}{k}[1-e^{-ikt}] \ \ \ \ \ \ \ \ \ \ \ \ \ \ \ \ \ \ \ \ \ \ \ \ \ \ \ \ \ \ \ \ \ \ \ \\
 \beta=\frac{\alpha}{(2\pi)^2}\int d^2 \hat{n}\sum_{polarization \ \hat{e}}| \sum_i \frac{(p_i \hat{e})\epsilon_i}{({\bf p}_i \hat{n})-p_{0i}}|^2=
 \frac{\alpha}{(2\pi)^2}\int d^2 \hat{n}\sum_{i,j=1,4} \frac{(p_i \cdot p_j) \epsilon_i \epsilon_j}
   {(p_i \cdot n)(p_j\cdot n)}
 \end{eqnarray}
  $e_i$ the charges of the emitting particles and $\epsilon_i=\pm 1$ according to incoming or outgoing electrons or positrons.
 
   However, before applying  the usual QED  boundary conditions, one needs to be very careful.  Following Ref.~\cite{Palumbo:1983aa}, one should first separate a possible  zero momentum mode, $\veck=0$ (ZMM), from all the modes, 
 writing
 \begin{equation}
 \label{eq:splitzeromode}
 \sum_\veck  {\bar{n}}_\veck [1-e^{-i (k\cdot x)}]={\bar n}_{\veck=0}[1-e^{-i \omega_o t}] + \sum_{\veck\neq 0}  {\bar{n}}_\veck [1-e^{-i (k\cdot x)}]  
 \end{equation}
  It is at this point, that  the continuum limit for Eq.~(\ref{eq:hx}) could be  taken, with
 \begin{equation}
 \label{eq:limit}
 \nbar_{\veck}\ \  \rightarrow continuum \ \  \rightarrow d^3 \nbar (\veck) =(2\pi)^6\frac{d^3 \veck}{\omega}|j_\perp(\omega,\veck)|^2
 \end{equation}
and 
 the expression to study becomes  
 \begin{equation}
 \label{eq:dPomegaZMM}
 dP_{ZMM}(\omega)=\frac{d\omega}{2\pi} \int dt e^{ i\omega t -h_{ZMM}(t)} 
 \end{equation}
 where
 \begin{equation}
 \label{eq:hxh0}
 h_{ZMM}(t)=h_0(t) +  h_{continuum}(t)=h_0(t) + \beta \int_0 ^E \frac{dk}{k}[1-e^{-ikt}]
 \end{equation}
Unlike $h_{continuum}(t)$, where 
 the infrared divergence is cancelled , isolating the  additional zero momentum term $h_0(t)$  requires the  introduction of    a fictitious photon mass  $\mu$, when taking the limit $k\rightarrow 0$.  
 With  the size of the quantization volume given by $L^3$, one can write 
 \begin{equation}
\label{eq:h0} 
  h_0(t)= {\bar n} _0 [1-e^{-i\omega_0 t}] = \frac{2\pi e^2}{L^3 \mu^3}|\sum_{i} \epsilon_i \bfv_i|^2  [1-e^{-i\mu t}]\approx i  \tilde{\omega} t
\end{equation}
one has 
\begin{equation}
\tilde{\omega}=\frac{2 \pi e^2}{L^3 \mu^3} \mu |\sum_{i} \epsilon_i \bfv_i|^2 \ \ \ \ \ n.r.   
\end{equation}
The theory is then defined by the limit $L\rightarrow \infty$ and $\mu \rightarrow 0$, as discussed in Ref.~\cite{Palumbo:1983aa}. In QED, with v.b.c., one  has $\tilde{\omega} \rightarrow 0$. However,  the existence of different boundary conditions in presence of the transition from quarks to hadrons, cannot be excluded. In such case, 
Equation~\eqref{eq:dPomega} is  modified into
\begin{equation}
\label{eq:dPomegaZMMint}
dP(\omega)_{ZMM}=\frac{1}{\gamma_e^{\beta} \Gamma(1+\beta)}\beta \frac{d\omega}{\omega-\tilde{\omega}} \left(  \frac{\omega-\tilde{\omega}}{E}\right)^{\beta} \Theta(\omega-\tilde{\omega}),  \ \ \ \ \ \gamma_e=1.781
\end{equation}

The possible consequences of such an expression would be a decrease in the radiative correction factor  for all $\omega > {\tilde \omega}$, where ${\tilde \omega}>0$ is a function of the properties (charge and momentum) of the emitting  particles and depends on the limiting procedure for  the length $L$
 of the finite quantization box.

To detect such effects, we shall search  for the appearance of the Zero Momentum Mode when   matter and radiation are in (unstable) equilibrium. Two cases will be examined,  initial state radiation where most precise result to   extract the $J/\Psi$ resonance width were obtained, and final state radiation in $Z^o$  jet  production where an excess of  anomalous soft photons was detected in comparison with   $Z^o\rightarrow  \mu^+ \mu^-$.     Namely, we shall    discuss the case of soft photons emitted when a resonance is produced in electron positron collisions, where one can see unexpected modifications of the usual expression  of Equation~\eqref{eq:BTdsigma}. 

\section{ISR corrections for narrow resonance} 
\label{sec:jpsi}
The calculation of Initial State Radiative  (ISR) corrections for  resonance production in $e^+e^-$ interactions became of interest in late 1960s   in view of the  measurements of  $e^+e^-$ interactions at colliders such as VEPP-2, Refs.~\cite{Baier:1968kq,Baier:1968wvg}, ADONE, Ref.~\cite{Pancheri:1969yx} and ACO, Ref.~\cite{Renard:1970sw}, but the problem became of urgency when an extraordinarily narrow resonance such as the $J/\Psi$ was detected.   Using Touschek's method  coupled to  its extension to 
coherent states,    in Ref.~ \cite{Greco:1975rm} it was shown that when  the natural width of a narrow resonance 
$\Gamma < \Delta_{exp}$,  the f.w.h.m.  becomes the intrinsic parameter  which regulates the radiative correction factor. The   corrected  cross-section at the peak was shown to be
\begin{equation}
\tilde{\sigma}(M)=\frac{6\pi^2 \Gamma_e \Gamma_h}{\sqrt{2 \pi} \sigma M^2 \Gamma} 
\big{(}\frac{\Gamma}{M}\big{)}^{\beta_i} 
\big{(}  1+\frac{\Gamma^2}{8\sigma^2}\big{)} 
\big{\{} 
1-\frac{\Gamma}{\sqrt{2\pi} \sigma} +\beta_i \big{[} \ln \frac{2\sqrt{2}\sigma}{\Gamma}-\frac{1}{2} \gamma_e
\big{]}
\big{\}} (1+C_f^{res})
\end{equation}
where the subscript $i,f$ refers to initial or final state, $\Gamma$ is the resonance f.w.h.m., $\sigma $ is the machine dispersion   and other quantities give  corrections as defined in Ref.~\cite{Greco:1975rm}. What is worth noticing is that the exponentiation of the soft photon corrections is not through the experimental resolution but through the (smaller) parameter $\Gamma=\Gamma_e +\Gamma_h$.  The shift of the correction parameter from $\Delta_{exp}$ to $\Gamma$ can be understood in terms of the correction arising from photons emitted in a hadronic environment, defined by non vanishing boundary conditions. 

\begin{figure}[htbp]
  \centering
\includegraphics[width=0.72\textwidth]{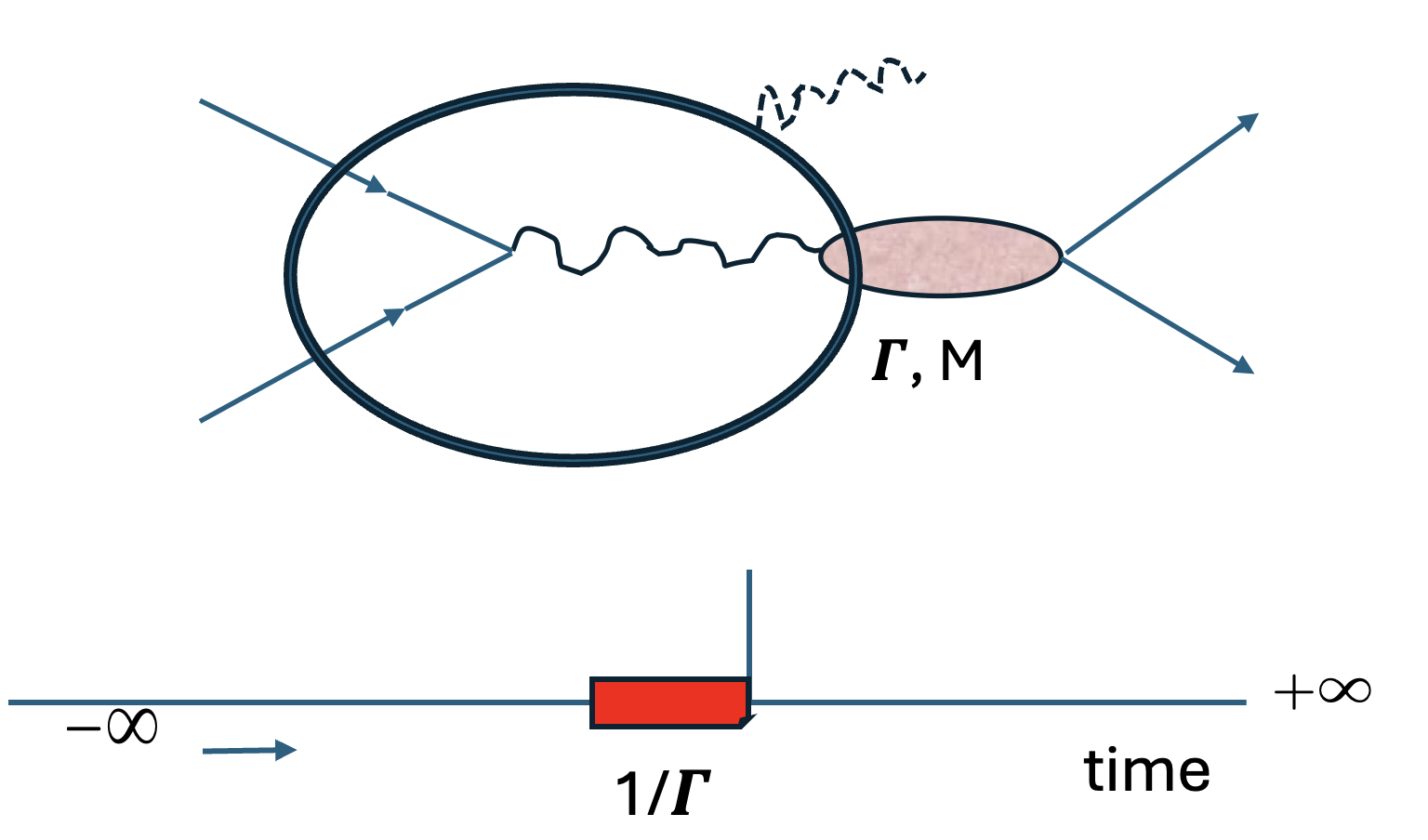}
\caption{A semi-classical description of the time development of the initial state from $t=-\infty$ to $t=+\infty$ in presence of a resonance indicating that  the initial state does not instantly disappear at t=0 to reappear at $t>0$, but is not observable during a time interval $\tau=1/\Gamma$. }
\label{fig:initialdelay}
\end{figure}

The  presence of a finite time region defined by the resonance width had been anticipated  in Ref.~\cite{Pancheri:1969yx}, and can be illustrated in  Figure~\ref{fig:initialdelay}.
A semiclassical description in terms of the charged current was proposed in  Ref.~\cite{Pancheri:1969yx} with the substitution
\begin{equation}
j_\mu(x)\rightarrow  j_\mu^{res}(x)=\sum_{i,f} \big{[}
 j_\mu^f(x) \theta(t)+ \mathcal{S}^{res}(\Gamma,M)\int dt_0 j^i_\mu (x)\theta(-t -t_0)e^{-S^{res}(t_0)}
\big{]} \label{eq:jres}
\end{equation}
with 
\begin{equation}
\mathcal{S}^{res}=\frac{\Gamma}{2}-i(2E-M)
\end{equation}

The expression for the corrected cross-section was to be applied to the  production of vector mesons such as  $\rho$  or $\phi$, and was still exhibiting  a correction factor dependent from  the experimental resolution. It was only when a {\it really} narrow resonance such as the $J/\Psi$ was discovered that a more accurate calculation uncovered the dominant role of the intrinsic width, as detailed  in  Ref.\cite{Greco:1975rm}. 

In light of the discussion in the previous section, our ansatz is that  the  displaced current in Equation ~\eqref{eq:jres} is related to  a zero momentum mode in the summation. Work is in progress to investigate the connection.

\section{Excess of soft photons and QCD temperature from  a Planck-distribution in a confined region of volume V (non v.b.c.)}
\label{sec:QCD temperature}
\begin{figure}[htbp]
  \centering
  \includegraphics[width=0.72\textwidth]{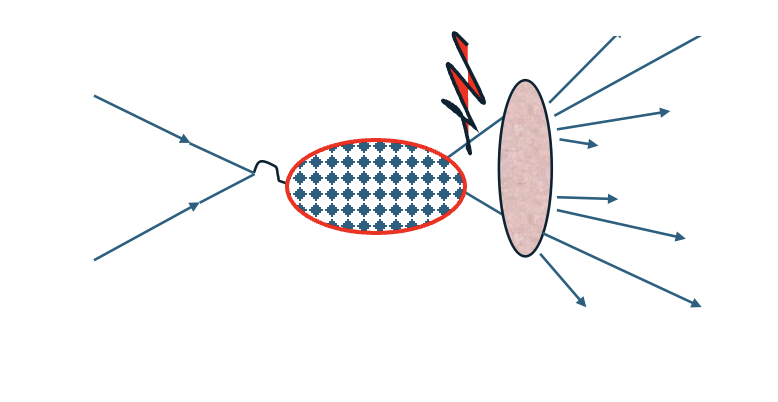}
\caption{A graphical representation of photon emission in the confined regime of a  $q-\bar{q}$ pair, produced by the $Z^o$ resonance, before its evolution into hadronic jets.}    
\label{fig:finaldelay}
\end{figure}

Another case of how Touschek's resummation formalism  could be applied to    detection of a zero momentum mode in photon-hadron interactions, can be found in  Ref.~\cite{Bailhache:2024mck}, which presents a recent survey of anomalous soft photon emission in a large number of measurements. This survey examines  soft photon measurements from purely hadronic reactions in 1979 to  more recent ones at LEP,  where the DELPHI collaboration, in  Refs.~\cite{DELPHI:2005yew,DELPHI:2007nmh}, reported a ratio of the measured photon yield as much as four times larger than  the  inner bremsstrahlung yield  calculated based on Low's theorem of Ref.\cite{Low:1958sn}.  For the process $e^+e^- \rightarrow n \ jets$ {\it vs} $e^+e^- \rightarrow \mu^+\mu^-$, Table 1 of Ref.~\cite{Bailhache:2024mck} indicates  $[\gamma_{meas}/\gamma_{brems}]^{DELPHI}=4.0\pm0.3\pm 0.1$. Many interpretations of these experimental  results have been advanced, as seen  in Ref.~ \cite{Reygers:2026niz}, including the appearance of cold quark-gluon plasma and observation of a new transient state  of matter as in Refs.~ \cite{Lichard:1990ye,Barshay:1994nh}. We shall examine it  in the context of a possible observation of a ZMM, manifesting itself as an excess of soft photons  observed in the hadronic decay of $Z^o\rightarrow jets$. As this process proceeds through creation of a $q-\bar{q}$  pair, it is characterized by a time interval defined by the hadronic width of the $Z^o$. The delay in producing the observed jets can be described in close analogy with the $J/\Psi$ case, as shown in Fig.~\ref{fig:finaldelay}.
 This is a   typical case of QED in a box,  differing  from  initial state radiation,  as  taking  place  {\it after} the resonance has decayed into the quarks which will evolve into hadronic jets. 

 In the following we shall show how the Delphi data  presented  in Ref.~\cite{DELPHI:2007nmh,DELPHI:2005yew} for anomalous production, are consistent with the hypothesis that the resonance  provides the size of the box and can give information on the QCD  temperature in the box. The argument, detailed in Ref.~\cite{pancheri2026excesssoftphotonproduction},  can be summarized as follows. 
 
Consider the distribution of photons of energy $\hbar \omega$ 
from a Planck distribution in a box of finite volume   $V_o$ at  temperature $k_B T$, with energy density and total number of photons  as 
\begin{equation}
\rho_\gamma(\omega;T)= (\frac{1}{\pi^2c^3}) \frac{(\hbar\omega)\omega^2 d\omega}{[e^{(\frac{\hbar\omega}{k_B T})}-1]}, \ \ \ \ \ \ \ \ 
N_\gamma(T, V) = (\frac{2 V_o}{\pi^2}) \Big{(}\frac{k_B T}{\hbar c}\Big{)}^3 \zeta(3) \label{eq:ngammatot}
\end{equation}
and estimate the volume  
$V_o=(4\pi/3)\Lambda^3$
 defining  
  the size of the box  through the hadronic width decay of the $Z^o$, i.e.  choosing   $\Lambda= (2\pi \hbar c/\Gamma) $
  with $\Gamma_{Z^o}=2.5$ GeV.
Since  $k_B T \propto \Gamma_Z \big{[}(\frac{N_\gamma}{jet})|_{Delphi-cuts} \big{]}^{1/3}$,
a  comparison of the number of photons from Equation~\eqref{eq:ngammatot} with the one measured by DELPHI, $(\frac{N_\gamma}{jet})|_{Delphi-cuts} = 1.17 \pm 0.06 \pm 0.27 \times 10^{-3}\gamma /jet$, allows to estimate the temperature of the box, after appropriate application of the experimental cuts.  For the temperature in a box defined by the time delay between the appearance of  quarks produced by the resonance decay and their  disappearance into hadron  jets, we find
$k_B T=(130 \div 152) $ MeV,
 also found in  Ref.~\cite{Grillo:1979wu}, 
  and in reasonable agreement with lattice calculation measurements, as in  Ref.~ \cite{Giordano:2026bqj}. 

\section{Looking for ZMM in extensions to QCD }
\label{sec:QCD-kt}
The application of Touschek's formalism to QCD transverse momentum distributions highlights  two questions of interest:   the behaviour of the strong coupling constant in the continuum distribution in the $k_t\rightarrow 0$ limit  and the  possible role of the zero momentum mode in  intrinsic transverse momentum effects  or in the origin  of the forward peak in proton proton scattering. 

\subsection{Touschek's resummation and extension to QCD in the continuum}

Early extensions to QCD in Ref.~\cite{Greco:1978te} were inspired by Touschek's formalism  and can be  found  in  phenomenological applications of  soft gluon resummation  to  transverse  momentum distributions in hadronic processes, such as  in Refs.~\cite{Parisi:1979se,Curci:1979bg}, and  later studies of the $W-p_t$ distribution in Ref.~\cite{Altarelli:1984pt}.

Integrating  $d^4P(K)$ in Equation~\eqref{eq:d4P} gives the general expression for   transverse momentum distributions in hadronic collisions generated by resummation of soft gluons,
Ref.~\cite{Pancheri-Srivastava:1976vnx}, namely
 \begin{equation}
  d^2P({\bf K}_\perp)=\frac{1}{(2\pi)^2} \int d^2{\bf b} e^{
  - i{\bf K}_\perp \cdot {\bf b} - \sum_{\bf k} \bar{n}_{\bf k} [ 1 -e^{i {\bf k}_t \cdot {\bf b}}] \label{eq:d2Pk}
   } 
\end{equation}
Ignoring  the possible zero momentum mode,  the continuum limit in Equation~\eqref{eq:d2Pk} leads to 
 \begin{equation}
d^2P({\bf K}_\perp)=\frac{1}{(2\pi)^2} \int d^2{\bf b}  e^{- i{\bf K}_\perp \cdot {\bf b} -h_{continuum}(\bf b)} \label{eq:d2Pkb}
\end{equation}
Its  application    to  small transverse momentum distributions in hadronic processes  needs to confront the question of the infrared limit of the strong coupling constant.   Dealing with  the QCD coupling constant  in the infrared region, 
 one could cut off the  lowest single gluon energies as in Ref.~\cite{Parisi:1979se}, or use a frozen expression with  $\alpha_s(k_t)=\frac{12 \pi}{11N_c-2N_f}\frac{1}{\ln[a+(k_t/\Lambda)^2]}$ as in Ref.~\cite{Greco:1978te}.
 
An  alternative     possibility  also exists, which  is to extend Touschek's treatment to  values of the single soft gluon energy down to  zero  by introducing a phenomenological ansatz for $\alpha_s(k_t)$, which is  singular as $k_t\rightarrow 0$ but integrable and which returns  to the asymptotic freedom expression for $k_t >> \Lambda$, proposed in Ref.~\cite{Nakamura:1983xp}. Namely, ignoring the possible zero momentum mode,  the continuum limit in Equation~\eqref{eq:d2Pk} is obtained with  
 \begin{equation}
h_{continuum}(\vecb,s)=\frac{8}{3\pi^2}\int_0^{q_{max}(s)}d^2{\bf k}_t\frac{\alpha_s^{int}(k_t^2)}{k_t^2}\ln[\frac{2 q_{max}}{k_t} ] [1-e^{i {\bf k}_t\cdot {\bf b}}], \ \  
 \alpha_s^{int}(k_t)\propto
 \frac{p}{\ln[1+p(\frac{k_t}{\Lambda_{QCD}})^{2p}]} \label{eq:alphas-p}
 \end{equation}
Under the  condition 
   $1/2< p<1$ in Equation~\eqref{eq:alphas-p},  the integral over $k_t $  will be finite, and  the  interpolating expression   $\alpha_s^{int}(k_t)$ 
can be seen to correspond to a phenomenological QCD potential 
rising at large distances,  as further discussed in the 
next subsection.

The  result of Equation~\eqref{eq:d2Pkb} leads to interpret  the function   $exp[-h_{continuum}(b,s)]$  as the partonic impact parameter distribution generated by resummation of soft gluon emission in high energy hadronic reactions, obtaining the probability distribution of initially collinear partons to scatter at impact parameter ${\bf b}$ as 
\begin{equation}
A(\vecb;s)=\frac{e^{-h_{continuum}(\vecb,s)}}{\int d^2 \vecb e^{-h_{continuum}(\vecb,s)}} \label{eq:Abs}
\end{equation}
  
\begin{figure}[htbp]
  \centering
\vspace{- 5cm}
  \includegraphics[width=0.7\textwidth]{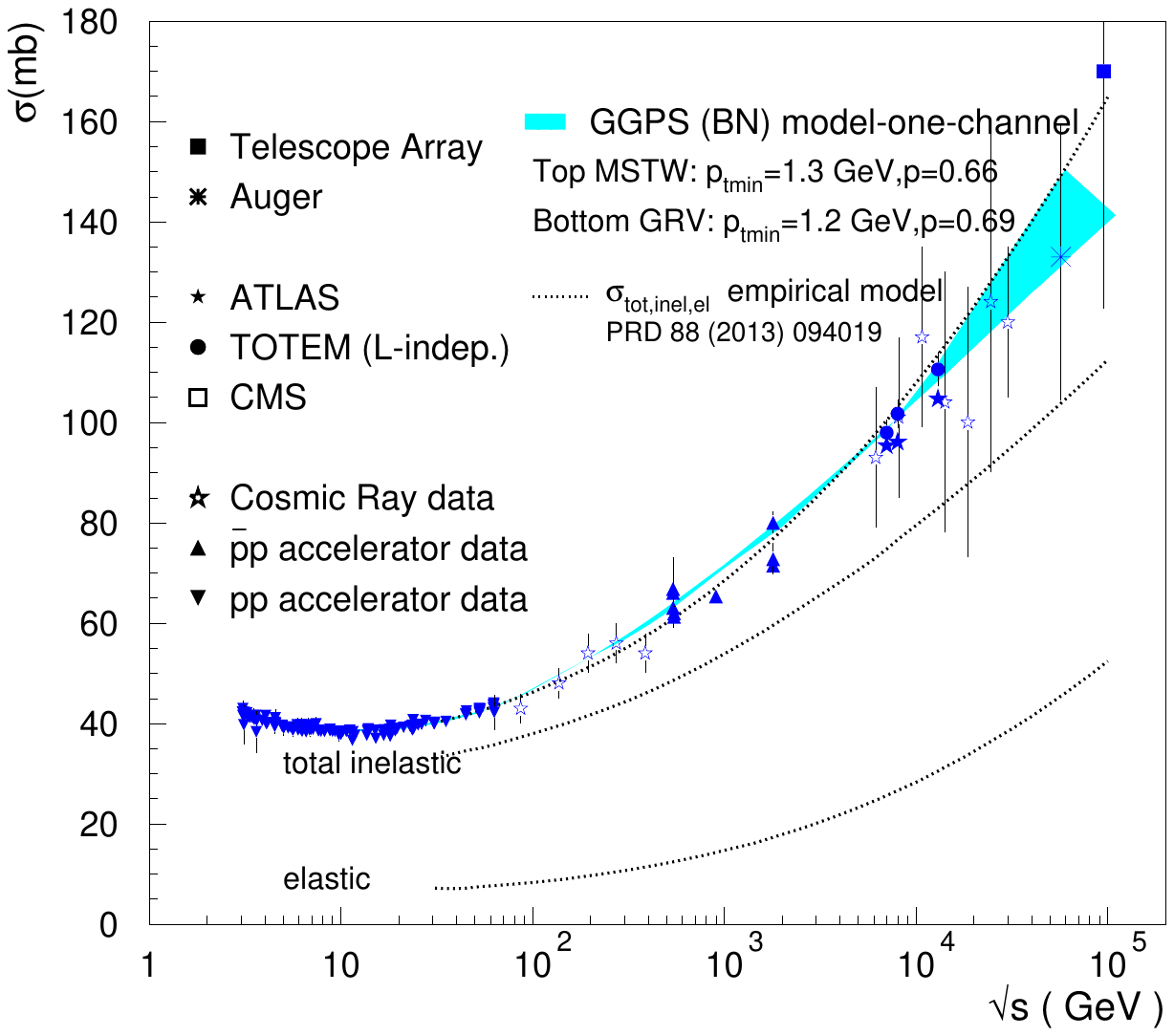}
\caption{Comparison between data for the total $pp$ cross-section with the resummation model described in the text, from Ref.\cite{Fagundes:2015vba}
  updated with 13 TeV data \cite{TOTEM:2018hki,ATLAS:2022mgx}.}
\label{fig:sigmatotal}
\end{figure}

\begin{figure}[htbp]
  \centering
\vspace{- 2cm}
\includegraphics[width=0.57\textwidth]{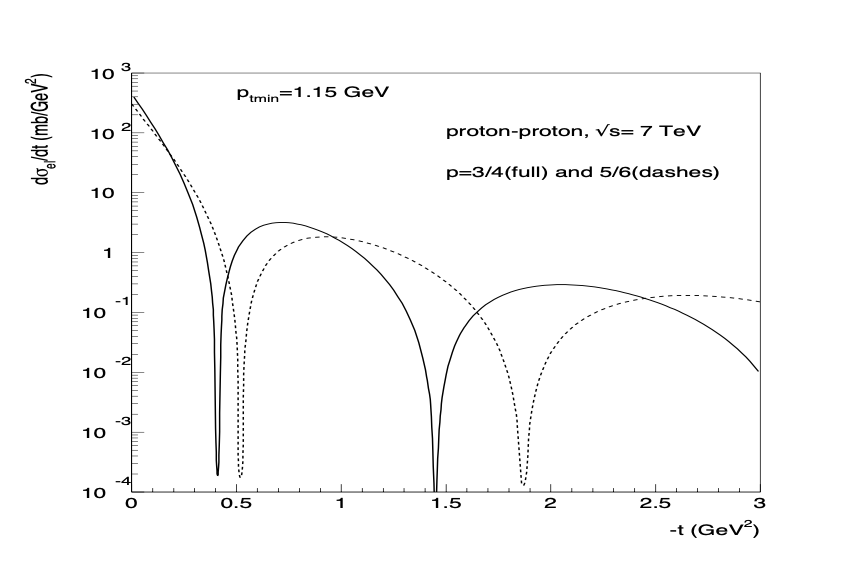}
 \includegraphics[width=0.4\textwidth]{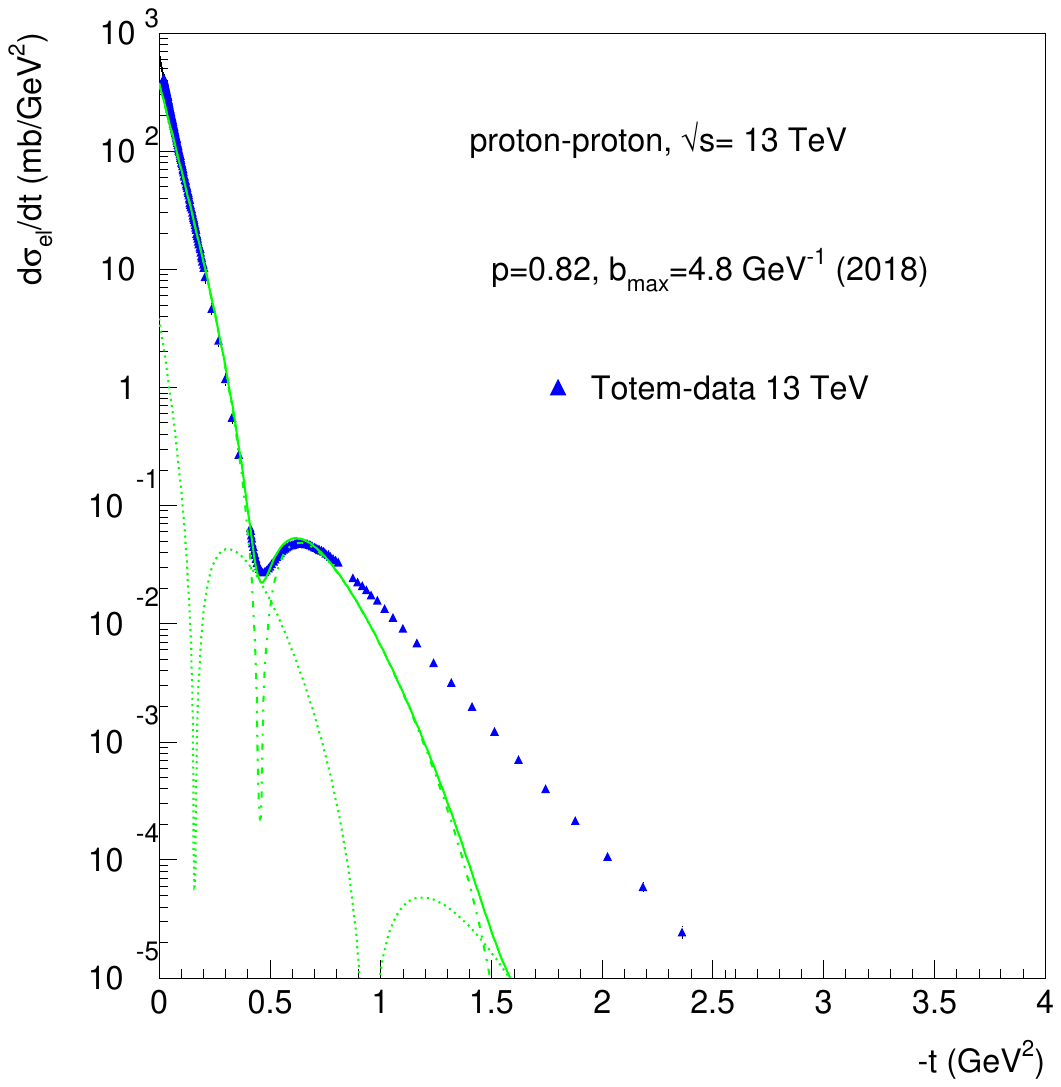}
\caption{Left panel: the differential elastic pp cross-section from  Equation ~\ref{eq:imA} with $\rho=0$ at 
$\sqrt{s}=7$ TeV with the one component eikonal model using  LO mini-jets and resummation, from Ref.~\cite{Pancheri:2014rga}. 
Right panel:  the comparison between  TOTEM data Ref.~ \cite{TOTEM:2018hki} at $\sqrt{s}=13$ TeV and the one component eikonal model of the text, after applying   an exponential cut-off  in the forward region.} 
\label{fig:sigma-diff}
\end{figure}

We have proposed the  normalized probability expression  of Equation~\eqref{eq:Abs} as   input in a model for  hadron scattering  dominated by semi-hard collisions. 
In this model  the total hadronic cross-section 
\begin{equation}
\sigma_{total} = \sqrt{4\pi}\  \mathcal{I}m \mathcal{A}(s,t=0)
\end{equation}
was calculated through  an eikonal  mini-jet model 
for  the scattering amplitude, i.e. 
with $t=-q^2$ and  
\begin{equation}
\mathcal{A}(s,q) = i \int bdb (1-e^{-\chi(b,s)})J_0(bq)+ \rho(s)\int bdb (1-e^{-\chi(b,s)})[J_0(bq)-\frac{qb}{2}J_1(qb)] \label{eq:imA}
\end{equation}
and 
 $\rho(s)=\mathcal{R}e\mathcal{A}(s,0)/\mathcal{I}m\mathcal{ A}(s,0)$. 
The eikonal function was calculated following  a  mini-jet model  proposed in Ref.~\cite{Durand:1988ax} as 
\begin{equation}
 \chi(b,s) =\chi_{soft}(b,s) +  \sigma_{mini-jets}(s,p_{tmin}) A(b,s)
\end{equation}
Using realistic PDF at LO,  and parametrizing $\chi_{soft}(b,s)$ in  the energy region $\sqrt{s}\le 30$ GeV,  this eikonal model has  been applied to describe the hadronic  total cross-section,  in $pp$ 
as well as in $\gamma p$, $\pi p$ and $\gamma \gamma $ scattering in 
Refs.~\cite{Godbole:2004kx,Godbole:2008ex,Grau:2010ju,Godbole:2011zz}. As shown in  Fig.~\ref{fig:sigmatotal} for proton proton scattering, the model provides  a description of the rise of the pp total cross-section through a large energy region, from  the CERN Intersecting Storage Rings up to the 13 TeV LHC data, using perturbative QCD and soft gluon  resummation.
The description of the energy behaviour of $\sigma_{total}$ 
is obtained with  a set of realistic phenomenological inputs such as LO parton densities for  the QCD mini-jet cross-sections with  $p_t\ge p_{tmin}\approx (1.1 \div 1.3)$ GeV, and the soft gluon resummation distribution with  a free parameter  $ p= (0.6\div 0.7)$. Changing the parameter  $p$  influences the position of the dip exhibited by the differential elastic cross-section,   as shown in the left  panel of Fig.~\ref{fig:sigma-diff},  where  only  the imaginary part of the amplitude is used, and for the case at  7 TeV LHC energy.

Upon adding the real part as in Equation~\eqref{eq:imA} and an {\it ad hoc} forward exponential cutoff $e^{t {b_{max}^2 }}$,  the model is also able to reproduce the main features of the differential cross-section, in the interval $\approx 0.1 \le -t \le 1$ GeV$^2$,  as shown in the right hand panel of Fig.~\ref{fig:sigma-diff} for the 13 TeV data. 
In the next subsection, we shall clarify the   physical  content of the parameter $p$ 
and advance a proposal for a parameter free expression for $\alpha_s^{int}(k_t)$.

 \subsection{A proposal for the strong coupling constant in the infrared region} 
 \label{subsec:QCDcontinuum}
  The phenomenological expression for $\alpha_s^{int}(k_t)$ in Equation~\eqref{eq:alphas-p} was obtained in Ref.\cite{Nakamura:1983am} through an argument which  extends  the Richardson interquark  potential,  proposed in Ref.\cite{Richardson:1978bt}, to cases other  than a bound state.

Consider the heavy quark potential proposed by Richardson   to unify quark confinement and asymptotic freedom, namely
 \begin{equation}
 V^{Richardson}(r)=\frac{8\pi}{33-2N_f}\Lambda\big( \Lambda r -\frac{f(\Lambda r)}{\Lambda r} \big{)}\rightarrow \Lambda^2 r  \ \ \ \ \ \ r\rightarrow \infty \end{equation}
which is linearly rising at large distances. This potential gives a fairly good  description of the observed spectrum of heavy quark bound states such as the $J/\Psi$ and the $\Upsilon$ and  corresponds to an expression for the strong coupling constant which interpolates  between asymptotic freedom and confinement without added parameters. 
 To extend Richardson proposal to  quarks not confined in a bound state,  such as in  the more general case of  
 soft gluons  emitted by  quarks produced and scattered  in hadronic  collisions,     we suggested   a  less confining environment  than in the bound state case, with an effective potential  
     $V(r) \rightarrow r^{2p -1}$   as $r \rightarrow \infty$, with    $1/2 <p<1$ for confinement and  $p=0$ corresponding to the Coulomb potential. The Fourier transform of such potential  leads  to Equation~\eqref{eq:alphas-p}.

The drawback to such approximation  is the introduction of the  external parameter $p$. Its appearance can be overcome by what can be seen to be 
  the simplest modification of Richardson expression for the strong coupling constant, namely 
 
\begin{equation}
\alpha_s^{bound \ state}(q^2)=\frac{12 \pi}{33-2N_f}\frac{1}{\ln[1+q^2/\Lambda^2 ]} 
\rightarrow \alpha_s(k_t)=\frac{1}{\ln [1+(\frac{k_t}{\Lambda})^{2 b_o}]} \label{eq:alphab0}
\end{equation}
corresponding to a potential asymptotically rising like  $r^{2b_0-1}$, with  $b_o=\frac{11 N_c - 2 N_f}{12 \pi}$,
  chosen according to the flavour type of the emitting quarks. 
  
 To embody  the  idea of a less confining space in our  description of the  total cross-section,  we have  introduced the  phenomenological  parameter $p$, which  gives  a useful  parametrization of the many complicate processes underlining hadronic scatterings, i.e.
\begin{equation}
\alpha^{int}_s(k_t)=\frac{1}{b_0}\frac{p}{\ln [1+p(\frac{k_t}{\Lambda})^{2 p}]} 
\end{equation}

Work is in progress  to better  identify  how general is Equation~\eqref{eq:alphab0}.

 \subsection{The ZMM and the forward peak}
\label{subsec:QCD-ZMM}
We now  
turn to  search for the zero momentum mode in the QCD extension of Touschek's formalism and  its effects on the  impact parameter distribution extracted from  $d^2{P(\vecK_\perp})$.  

 We   note that the search for the zero momentum mode in purely hadronic collisions may   shed light to 
Bjorken's femtouniverse of Ref.~\cite{Bjorken:1979hv} and shall now
 explore  the existence of a zero momentum mode in the  transverse momentum  QCD distribution 
 of soft gluons emitted in quark collisions,  in search of clues to the 
   QCD origin of the  forward peak exhibited  in proton proton elastic differential cross-section.

Following the same steps as we did with the energy distribution in  the QED case, we separate out the zero mode from the continuum, as
\begin{equation}
d^2P({\bf K}_\perp)=\frac{1}{(2\pi)^2} \int d^2{\bf b}  e^{- i{\bf K}_\perp \cdot {\bf b} -h_0(\bf b)-h_{continuum}(\bf b)}
\end{equation}
and then take the limit $\veck \rightarrow 0$, obtaining, Ref.~\cite{Pancheri:2024iww},
\begin{equation}
 h_0({\bf b})={\bar n}_0 [1-e^{i{\bf b}\cdot {\bf k_t}_0}]
\approx {\bar n}_0  [-i{\bf b}\cdot {\bf k}_0+b^2 k_0^2+...] 
\end{equation}
Since the distribution is even in the momentum space, the term $ {\bf b}\cdot {\bf k}_0$ will cancel,  upon performing the angular integration, and the impact parameter distribution can now be written as 
\begin{equation}
\mathcal{N}_{ZMM} A_{with \ ZZM}(b)
=\mathcal{F}
\big{\{}  
d^2P({\bf K}_\perp)_{ZMM}
\big{\}}
=e^{- \mu_g^2 {\bar n}_0 b^2 -h_{continuum}(b,s)} \label{eq:ZMMQCD}
\end{equation}
 where  $ \mu_g$ is a fictitious soft gluon mass, with  limit to zero still  to be investigated, and  $\mathcal{N}_{ZMM}$ is a normalization factor such that $\int A_{with \ ZZM}({\bf b},s)=1$. 
We thus see that  the impact parameter distribution, generated by soft gluon emission   through Touschek's resummation formalism, acquires a Gaussian cut-off from the zero momentum mode, in addition to the  $b^{2p}$ cut-off exhibited by the continuum distribution discussed in Ref.~\cite{Corsetti:1996wg}. 
Whether such additional term could lead to extract an exponential cut-off in $-q^2$, such as the   {\it ad hoc} term $e^{t b^2 
_{max} }$, is presently under investigation. Worth of notice  is that 
the plot in the r.h. panel of Fig.~\ref{fig:sigma-diff} indicates that, after application of such  {\it ad hoc} cut-off in momentum space, the model gives a good reproduction of  
 the TOTEM data in the region for $0.1 <-t< 1.0$ GeV$^2$,   where  mini-jets from parton parton scattering are expected to dominate,  since,  past the bump,  contributions from channels other than $2\rightarrow 2$, such as three gluon states 
 with C-odd contributions to the scattering, may appear. The  agreement to data in  a region  with important structures such as the forward slope, a dip and a bump, can give confidence to  a zero momentum mode as a basic component of any description of hadronic processes, and stresses  the interest in Touschek's formalism.
 
 We note that ours  is a one  component eikonal model which  aims to eliminate/reduce  free  parameters, with  work   in progress    to   relate the gaussian cut off in $b-space$ to the slope of the forward peak and  test the need for  two or more components, as in the Good and Walker formalism  of Ref.~\cite{Good:1960ba},  and  for instance Ref.~ \cite{Khoze:2020plm}.
 
  Work is in progress to show that  $ \mu_g^2 {\bar n}_0 ({ -q^2\rightarrow 0})  \rightarrow 0$ 
thus not affecting the previous successful phenomenology for the total cross-section energy dependence,  obtained from our  elastic scattering model at $t=-q^2=0$. The model we have presented has been applied to the Tevatron data and has been  able to accomodate the whole data range from ISR to 13 TeV. 

 \section{Summary and outlook} A previous analysis  of zero momentum modes in gauge theories has been extended  to searches of their presence in photon-hadron or purely hadronic  interactions.

We have used a resummation formalism developed by Touschek to estimate precise radiative effects in electron positron collisions, based on a semi-classical statistical derivation, which allows separation of continuum from discrete modes. 
 We have seen manifestation of a zero mode in resonance production and have searched for it in proton proton scattering, in energy ranges from the CERN ISR to LHC. 
 
 After discussing the appearance of ZMM in photon-hadron interactions such as vector mesons or $Z^o$ production in $e^+e^-$ collisions, we have studied the extension of the  formalism to QCD and some applications to hadronic cross-sections, including both the continuum and the zero momentum mode contributions. Such extensions  show the  power of the formalism in  analyzing  proton proton scattering amplitudes and the role played by the infrared limit of the strong coupling constant. 
 
Future plans include  further study of the ZMM effect in the forward region in pp scattering, and  application of  the formalism 
  to estimate   the intrinsic transverse momentum of partons     in comparison   with the recent measurements of Ref.\cite{CMS:2024goo}.

\section*{Acknowledgements}
We are very grateful to  Hannes Jung and  other organizers of this Extreme (and extra-ordinary) QCD  workshop  
for offering a platform for  otherwise difficult exchanges. Thanks are due to F. Palumbo for very productive discussions about zero momentum modes.  
    We thank Agnes Grau and Daniel Fagundes, who contributed to prepare  the  plots shown  in the text.

\bibliographystyle{QCDEX2026}
\bibliography{QCDextremeszeromode}

\end{document}